# DICE 2.0: An upgraded apparatus for the Detection of Internal Conversion Electrons

Names of the authors: Lauren E. REED[1]*, Christoph E. DÜLLMANN[1,2,3], Dennis RENISCH[1,2], Jean VELTEN[1], Clemens ZIRBES[1]

Title: DICE 2.0: An upgraded apparatus for the Detection of Internal Conversion Electrons

Affiliation(s) and address(es) of the author(s): [1] Department Chemie - Standort TRIGA, Johannes Gutenberg-Universität Mainz, 55099 Mainz, Germany. [2] Helmholtz-Institut Mainz, 55099 Mainz, Germany. [3] GSI Helmholtzzentrum für Schwerionenforschung GmbH, 64291 Darmstadt, Germany.

E-mail address of the corresponding author: lreed@uni-mainz.de

# DICE 2.0: An upgraded apparatus for the Detection of Internal Conversion Electrons

Lauren E. Reed[a,*], Christoph E. Düllmann[a,b,c], Dennis Renisch[a,b], Jean Velten[a], Clemens Zirbes[a]

[a] *Department Chemie – Standort TRIGA, Johannes Gutenberg-Universität Mainz, 55099 Mainz, Germany*

[b] *Helmholtz-Institut Mainz, 55099 Mainz, Germany*

[c] *GSI Helmholtzzentrum für Schwerionenforschung GmbH, 64291 Darmstadt, Germany*

* *Corresponding author: lreed@uni-mainz.de (L.E. Reed).*

## ABSTRACT

The upgraded Detection of Internal Conversion Electrons (DICE 2.0) apparatus was commissioned to investigate the deexcitation of the ~ 26-min nuclear isomer $^{235m}U$ through detection of low-energy internal-conversion (IC) electrons. Its environment-dependent half-life makes $^{235m}U$ of particular interest for investigating the influence of electronic structure on nuclear deexcitation. DICE 2.0 integrates recoil-ion collection from thin $^{239}Pu$ sources, under-vacuum sample transfer, and IC-electron detection, reducing decay losses while preserving the implantation environment. A previously developed, Geant4-based $^{235m}U$ recoil-transport and collection framework was evaluated at eight $^{239}Pu$ sources with thickness of 24–89 nm to predict recoil-collection efficiencies and rates, otherwise impractical to determine by conventional α-spectrometry. Source thicknesses of 45–55 nm is predicted to maximise area-normalised recoil-collection rates. The simulated mean implantation depth was 8.98(3) nm, decreasing with increasing source thickness before approaching a plateau at 25–35 nm. Overall IC-electron detection efficiencies ranged from 0.85(8) % to 1.54(16) %, exhibiting a thickness dependence qualitatively consistent with the simulated implantation behaviour. An effective $^{235m}U$ half-life of 26.126(62) min was measured using the standard collection assembly, reducing the uncertainty by a factor of 6.5 compared with the DICE prototype. Measurements using Zr, Ti, Ni, Al and Re host materials revealed statistically significant differences in the effective half-lives. Estimated host-associated half-lives ranged from 26.01(16) min for Zr to 26.99(17) min for Re, corresponding to a ~ 4 % variation in half-life. These results establish DICE 2.0 as a quantitative platform for investigating recoil collection, low-energy IC-electron emission, and material-dependent nuclear deexcitation.

***Keywords:*** $^{235m}U$; low-energy nuclear isomer; internal conversion; low-energy electrons; half-life measurement; electron-detection efficiency.

## 1. Introduction

Ultra-low-lying nuclear isomers such as $^{229m}Th$ and $^{235m}U$ are of considerable interest due to the unique interplay between nuclear and atomic structure and their potential applications in precision measurement and fundamental physics [1–3]. $^{235m}U$ ($I^{\pi} = 1/2^{+}$, $t_{1/2}$ ~ 26 min), the second-lowest known nuclear isomer, lies at an excitation energy of 76.74(2) eV [3]. It is populated through the α-decay of $^{239}Pu$ ($t_{1/2}$ = 24110(30) a, α-decay branching ratio, $b_{\alpha} \approx 99$ %) and produced with a recoil kinetic energy, KE, of 86.2 keV [4]. The isomer deexcites to the $^{235}U$ ground state ($I^{\pi} = 7/2^{-}$) through a highly converted E3 transition (conversion coefficient $\alpha \approx 10^{21}$) [3–4]. The low transition energy leads to internal conversion (IC) proceeding in the outer atomic shells, resulting in the emission of electrons with kinetic energies of only a few tens of eV [5–7].

Since IC involves atomic electrons, the deexcitation rate of $^{235m}U$, and consequently its half-life, can be influenced by the surrounding chemical environment. Previous studies have demonstrated variations in the $^{235m}U$ half-life depending on its chemical form, oxidation state, and host material [6–10]. The dependence of the half-life on its local environment makes it an important observable for investigating the influence of electronic structure on nuclear deexcitation. Accurate and reproducible measurements are therefore important for characterising the deexcitation of $^{235m}U$ under different material conditions and providing a basis for future investigations of these effects. Experimentally, however, studying the deexcitation through detection of the emitted IC-electrons is technically challenging. Such low-energy electrons have short mean free paths in solids limited to a few atomic layers and are difficult to detect using conventional methods [11].

To investigate the deexcitation of $^{235m}U$ experimentally, a prototype apparatus for the Detection of Internal Conversion Electrons (DICE) was developed at Johannes Gutenberg University Mainz, Germany [12]. In the original arrangement, $^{235m}U$ α-recoil-ions produced from thin recoil-ion sources of $^{239}Pu$ were collected and transferred to DICE, where the IC-electrons emitted during subsequent $^{235m}U$ deexcitation were detected. Using this approach, a preliminary $^{235m}U$ half-life of 26.2(4) min was determined, in good agreement with literature values [8–10, 12]. Although this established the feasibility of the measurement, technical limitations of the prototype restricted the attainable measurement precision and quantitative assessment of the experimental performance, motivating substantial upgrades to the apparatus.

DICE 2.0 was developed to address these limitations. The upgraded apparatus integrates recoil-ion collection and electron detection within a single vacuum environment. $^{235m}U$ recoil-ions from thin $^{239}Pu$ sources are collected within the apparatus, after which the collected sample is transferred and positioned under vacuum in front of a microchannel-plate (MCP) detector, where the emitted IC-electrons are counted. Unlike the prototype, this eliminates the need to remove and physically transfer the sample between separate systems, reducing decay losses while preserving the implantation environment.

In addition to determining the $^{235m}U$ half-life, DICE 2.0 enables quantitative assessment of the overall IC-electron detection efficiency. Unlike the half-life determination, which relies on the time dependence of the measured electron count rate, determining the detection efficiency requires knowledge of the number of $^{235m}U$ nuclei available for measurement. This can be obtained from the total recoil-collection efficiency, which describes the fraction of $^{235m}U$ recoils that escape the $^{239}Pu$ source, reach the collection material, and are implanted within it [13]. This allows the recoil-collection rate to be calculated, providing a measure of the yield of the complete recoil-collection process and a basis for assessing source thicknesses and optimisation for different recoil-yield requirements. However, direct determination of the total recoil-collection efficiency by classical α-spectrometry is impractical because of the very long half-life of the $^{235}U$ ground state ($t_{1/2} = 7.04(1) \cdot 10^8$ a) [4].

To provide the required prediction of the collected $^{235m}U$ population, a comprehensive Geant4-based [14-16] recoil-ion transport and collection framework was developed [17]. The framework was evaluated against experimental $^{224}Ra$ recoil-collection measurements using $^{228}Th$-spiked $^{239}Pu$ recoil-ion sources, with six of seven experimental measurements reproduced within $1.5\sigma$. The framework was subsequently applied to $^{235m}U$ recoils from $^{239}Pu$ sources to obtain source thickness-dependent predictions of the total $^{235m}U$ recoil-collection efficiency [17].

The predicted collected $^{235m}U$ activity at the end of collection then provides the basis for determining the overall IC-electron detection efficiency by comparing the predicted activity with the fitted initial electron count rate. This efficiency represents the probability that an IC-electron emitted during $^{235m}U$ deexcitation ultimately produces a registered detector signal, accounting for electron escape from the collection material, transport to the MCP and its detection. Quantifying the efficiency characterises the effective response of the complete electron-detection system. It also provides a basis for investigating factors that influence their detection, including their kinetic energy, the material through which they must travel, the geometry and operating conditions of the detection system. Its determination under different source and collection conditions is therefore important for understanding the response of the apparatus and interpreting measurements of low-energy IC-electrons.

Here, we describe the commissioning and operation of DICE 2.0 and report measurements of the $^{235m}U$ nuclear half-life and overall IC-electron detection efficiency following recoil-collection from $^{239}Pu$ recoil-ion sources. The previously developed Geant4-based $^{235m}U$ recoil-ion transport and collection framework [17] is used to examine the implantation behaviour of collected $^{235m}U$ recoils and to predict the total $^{235m}U$ recoil-collection efficiency and corresponding collection rates for the investigated sources. This enables the collected $^{235m}U$ activity at the end of recoil collection to be predicted, and when compared with the fitted initial electron count rates, determine the overall IC-electron detection efficiency and examine its variation across the sources. Furthermore, measurements using different collection host materials are performed to assess the sensitivity of DICE 2.0 to variations in the $^{235m}U$ half-life arising from changes in the implantation environment. The results demonstrate the improved precision and reproducibility achieved with DICE 2.0 and provide insight into the factors influencing the detection of low-energy IC-electrons. The measured half-life characterises $^{235m}U$ deexcitation following implantation in the host materials of the DICE 2.0 collection assembly under vacuum, establishing a basis for subsequent studies of material-dependent $^{235m}U$ nuclear deexcitation.

## 2. DICE 2.0 apparatus

The DICE 2.0 apparatus (Figure 1) consists of three interconnected vacuum chambers. The first, the recoil-collection chamber, houses the recoil-ion source positioned above a collection assembly, which is shown in detail in Figure 2. Some of the recoil-ions produced by the source escape the source layer, travel to the collection assembly and become implanted within it. Following collection, the assembly is transferred through the second chamber, the transfer chamber, into the third chamber, the particle-detection chamber. Here, the assembly is positioned in front of an MCP detector, which detects the IC-electrons emitted during the subsequent deexcitation of the implanted recoil nuclei. The interconnected chambers allow the collected sample to be moved from the collection position to the detection position while remaining under vacuum.

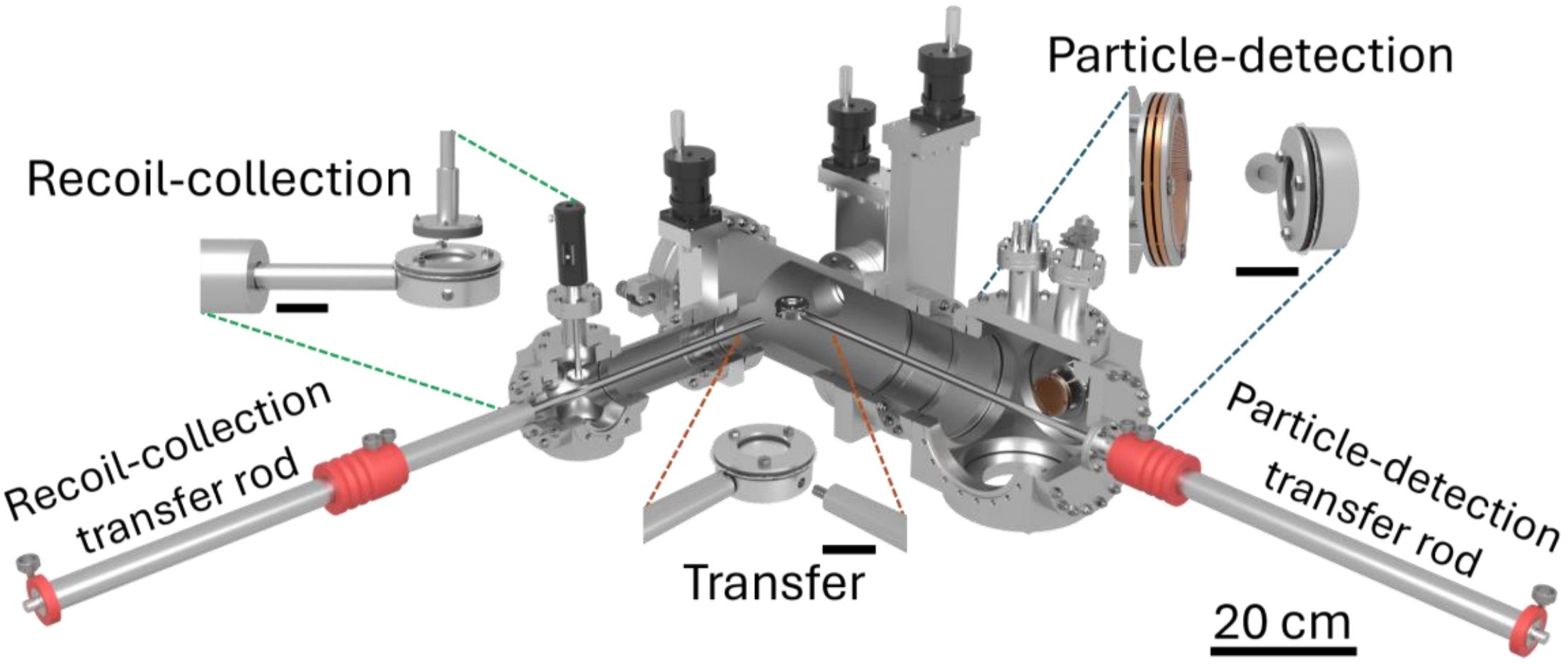

**Figure 1:** Cutaway schematic of the Detection of Internal Conversion Electrons 2.0 (DICE 2.0) apparatus, illustrating the three interconnected chambers and two manually operated transfer rods. The recoil-collection chamber is shown on the left, the transfer chamber in the middle, and the particle-detection chamber on the right. The recoil-collection chamber inset shows recoil collection occurring. The transfer chamber inset shows the collection assembly in the intermediate transfer position between the two transfer rods after collection has occurred, before transfer for electron detection. The particle-detection inset shows the collection assembly in the electron-detection position during measurement. All inset scale bars are approximately 25 mm.

The recoil-collection chamber houses the radioactive recoil-ion source, which contains an α-emitting radionuclide. For the $^{235m}U$ measurements described here, the source material is $^{239}Pu$. The source is mounted in an insulated source holder (Figure 2) attached to a small linear feedthrough (Hositrad, 25.4 mm), which allows the distance between the source and collection assembly to be adjusted. During collection, the typical source-to-assembly separation was approximately 9.5 mm. The source holder accommodates sources up to 25 mm in diameter. The collection assembly is positioned beneath the source and is attached to a manually operated recoil-collection transfer rod (Hositrad HOMTS, 700 mm). In its standard configuration, the collection assembly comprises a 25 μm thick Ti foil (HMW Hauner GmbH, 99.6 %, 49 mm diameter) held between electrically insulating thin polymer discs and secured between two aluminium discs to form a mechanically stable grounded assembly (Figure 2). In this configuration, a Ti foil diameter of 22 mm is exposed to the $^{239}Pu$ source, while the overall assembly diameter is 49 mm. The term collection assembly refers to the complete structure, including the host material foil and its supporting components, since recoils can become implanted in these different materials. Before recoil-collection, the chamber is evacuated to approximately $1 \cdot 10^{-3}$ mbar using a dry scroll pump (Agilent IDP-10), with the pressure monitored using a pulsed Pirani gauge (Pfeiffer TPR 270). A gate valve separates the recoil-collection chamber from the transfer chamber and remains closed except during transfer of the collection assembly.

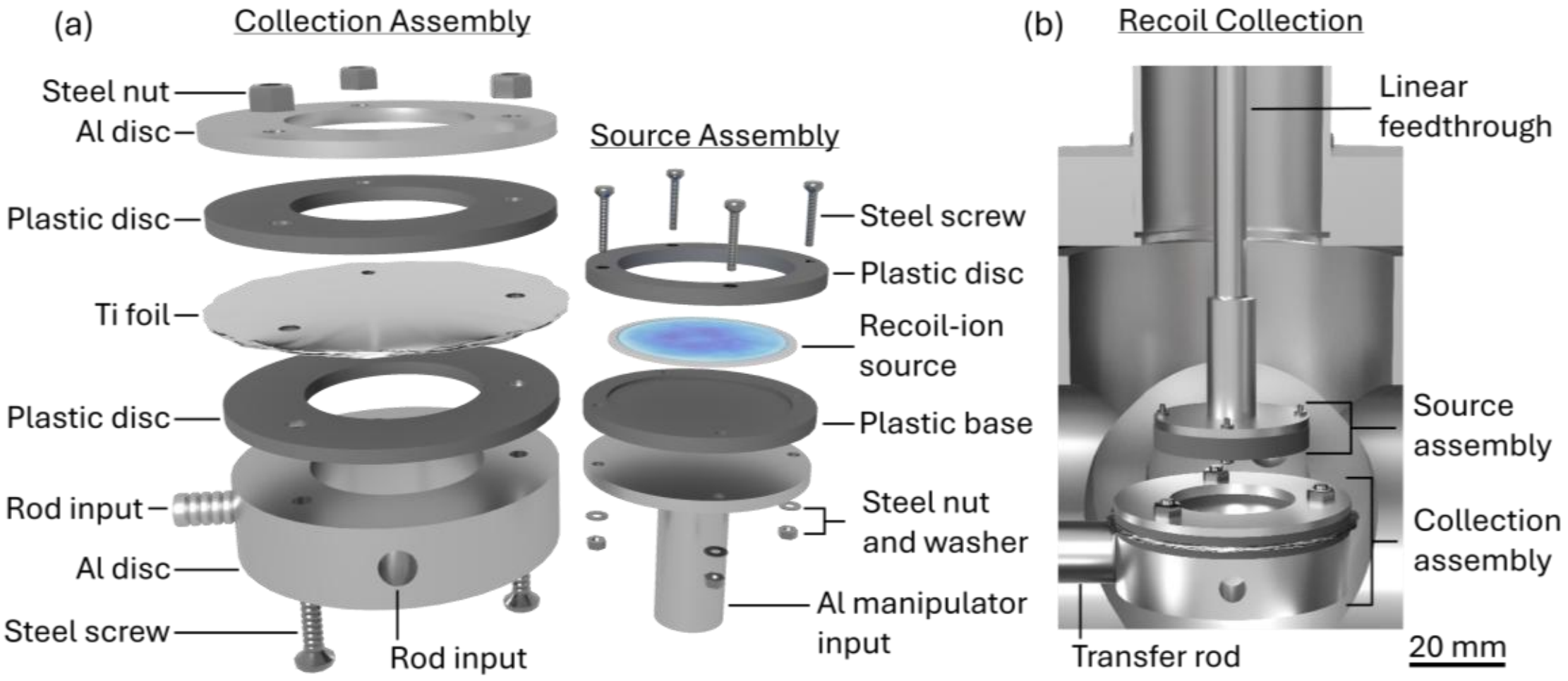

**Figure 2:** Recoil-ion collection in the Detection of Internal Conversion Electrons (DICE) apparatus. (a) Exploded view of the source and collection assemblies, illustrating their geometry. The source assembly contains a $^{239}Pu$ recoil-ion source deposited on a Si wafer. (b) Cutaway schematic of the recoil-ion collection chamber, showing the source assembly positioned above the collection assembly during recoil-ion collection. The collection assembly is attached to the recoil-collection transfer rod, which allows it to be positioned beneath the source and subsequently moved into the transfer chamber. The source assembly is attached to a separate linear feedthrough, which controls the distance between source and collection assembly.

The transfer chamber connects the recoil-collection and particle-detection chambers and provides the space in which the collection assembly is transferred between them. Following recoil-collection, the recoil-collection transfer rod moves the implanted assembly into this chamber, where it is handed over to a second, manually operated particle-detection transfer rod (Pfeiffer magnetically coupled rotary/linear feedthrough, 750 mm). Both rods can be translated and rotated to move the assembly between chambers while maintaining the vacuum environment. Mechanical stops and locks define the transfer positions, allowing the assembly to be positioned accurately and reproducibly. The transfer chamber has a quick-access door through which collection assemblies can be introduced into or removed from DICE 2.0. The independent transfer rods additionally allow a fresh collection assembly to be prepared for recoil-collection while a previously implanted assembly is being measured in the particle-detection chamber.

Following handover to the particle-detection transfer rod, the collection assembly is withdrawn into the particle-detection chamber and positioned at a fixed distance of 22 mm from the MCP entrance for electron counting. The particle-detection chamber is separated from the transfer chamber by an ultra-high-vacuum (UHV) gate valve (Pfeiffer GVM-S06500), which remains closed except during transfer of the collection assembly. The chamber is oriented at 90 ° relative to the recoil-collection chamber, such that there is no direct line of sight between the radioactive source and the MCP detector. This arrangement reduces the possibility of particles emitted from the source reaching the detector, including when both gate valves are open during assembly transfer. The particle-detection chamber is maintained at a pressure of $\leq 1 \cdot 10^{-7}$ mbar using a turbomolecular pump (Pfeiffer HiCube 300 Eco). During measurements, the combined Pirani/Bayard-Alpert gauge (Agilent FRG-270) is switched off to minimise background. A two-stage MCP (RoentDek Handels GmbH DET40 with timing anode) is used for low-energy electron detection. A $Cu_{98}Be_2$ mesh (optical transmission > 80 %, 1 mm cell spacing) is positioned approximately 1 mm in front of the MCP entrance and biased to +20 V. The MCP is operated at +200 V (front plate), +2500 V (back plate), and +2700 V (anode) using ISEG NHQ 203M high-voltage NIM modules. A passive pull-up protection circuit (RoentDek Handels GmbH HVT4) allows the MCP front plate to operate with the same polarity as the remaining detector electrodes. The detector signals are decoupled (RoentDek Handels GmbH HFSD-BNC), amplified (ORTEC VT120C +12 V fast preamplifier), discriminated (ORTEC 584 constant-fraction discriminator, 60 mV threshold) and counted using a field-programmable gate-array (FPGA; TUL PYNQ-Z2)-based data acquisition system. The mesh bias and discriminator threshold were selected through experimental optimisation to suppress background while maintaining sensitivity to low-energy electrons. The MCP bias was set according to the manufacturer's recommendations for electron detection.

# 3. Material and methods

## *3.1. Recoil-ion source preparation and characterisation*

The eight $^{239}Pu$ recoil-ion sources used for the DICE 2.0 $^{235m}U$ measurements (Table 1) were selected from the batch prepared and characterised in [13]. Their $^{239}Pu$ activities ranged from 48 to 185 kBq, with source-layer thicknesses of 24–89 nm. The active source area had a diameter of approximately 22 mm. The source identifiers follow the nomenclature used in [13]. Unless otherwise indicated, the sources were deposited by molecular plating [18] onto 25 mm diameter, 525 µm thick, single-side-polished Si substrates and dried in air. Sources with the suffix “a” were deposited on 25 mm diameter, 25 µm thick Ti substrates, while the suffix “b” denotes oven-dried sources. The layers were generally crack-free and homogeneous. The source preparation, activity determination, thickness reconstruction, and characterisation are described in detail in [13].

**Table 1:** $^{239}Pu$ activities and source-layer thicknesses of the eight recoil-ion sources used for the DICE 2.0 $^{235m}U$ measurements. Source identifiers follow the nomenclature in [13]. The suffix “a” denotes a Ti substrate, while “b” denotes an oven-dried source. Sources without a suffix were deposited on Si substrates and dried in air.

| Source ID | $^{239}Pu$ Activity [kBq] | Thickness [nm] |
| --- | --- | --- |
| 1 | 48(3) | 24.0(16) |
| 2a | 52(4) | 25.3(17) |
| 5b | 70(5) | 35.8(24) |
| 9b | 101(7) | 51(3) |
| 12 | 134(9) | 64(4) |
| 13 | 137(9) | 65(4) |
| 16b | 172(12) | 83(6) |
| 17a | 185(14) | 89(7) |

## *3.2. $^{235m}U$ recoil-collection and efficiency prediction*

The total $^{235m}U$ recoil-collection efficiency cannot be determined directly by conventional α-spectrometry because the $^{235}U$ ground state is extremely long-lived, resulting in negligible activity for practical α-spectrometric quantification. Instead, the Geant4-based recoil-transport and collection framework developed in [17] was used to predict the total $^{235m}U$ recoil-collection efficiencies for the sources listed in Table 1. The framework provides continuous, thickness-dependent functions derived from Geant4 simulations describing the different stages of recoil transport and collection.

In brief, Geant4 simulations were performed to track $^{235m}U$ recoil-ions generated within $^{239}Pu$ source layers of discrete thicknesses on a Si substrate, reproducing the source and collection assembly geometries and materials of DICE 2.0. The total recoil-collection efficiency was determined as the fraction of all generated recoils ultimately retained within the collection assembly. It therefore accounts for losses during recoil escape from the source, transmission to the collection assembly and subsequent retention within it. Thickness-dependent functions were fitted to describe the simulated efficiencies. The experimental validation of the transport framework was performed using $^{224}Ra$ recoil-collection measurements from $^{228}Th$-spiked $^{239}Pu$ recoil-ion sources on Si substrates using DICE 2.0 [17]. The $^{224}Ra$ recoil energy of 96.6 keV is close to the $^{235m}U$ recoil energy of 86.2 keV, providing a relevant experimental test of the transport framework. Six of seven experimental measurements were reproduced within $1.5\sigma$. Although the agreement supported the application of the framework to $^{235m}U$, it does not constitute direct experimental validation of the $^{235m}U$ collection efficiencies themselves. No empirical correction based on the $^{224}Ra$ residuals was applied to the $^{235m}U$ predictions, since the available measurements do not establish that any model–experiment bias is transferable between the two recoil species. Further details of the simulations, efficiency modelling and experimental validation are provided in [17].

For the present work, the fitted thickness-dependent functions reported in [17] for $^{235m}U$ recoils were evaluated at the $^{239}Pu$ layer thickness of each source in Table 1. This provided the predicted escape, transmission, retention, and total recoil-collection efficiencies for each source. The predicted uncertainty included contributions from fitted-parameter covariance, residual scatter between the discrete Geant4 simulations and the continuous functions, and uncertainty in the source-layer thicknesses. No additional simulations or model refitting were performed in the present work. The thickness-dependent $^{235m}U$ functions reported in [17] were derived from simulations using a Si substrate. These functions were also applied to the two sources deposited on Ti substrates in the present measurements. This approximation is supported by the cross-substrate $^{224}Ra$ simulations, which showed that substrate-dependent differences in total collection efficiency become small above source thicknesses of approximately 20 nm and converge completely by approximately 25 nm [17]. All eight DICE 2.0 sources have thicknesses within or above this regime. Although separate $^{235m}U$ simulations using a Ti substrate were not performed, the Si-based functions were therefore considered an appropriate approximation for evaluating the two Ti-backed sources.

Following the approach used to calculate area-normalised $^{235m}U$ recoil-escape rates in [13], the area-normalised $^{235m}U$ recoil-collection rates were calculated using the $^{239}Pu$ source activities and active source areas characterised and reported in [13], together with the predicted total $^{235m}U$ recoil-collection efficiencies obtained in the present work. This calculation accounts for losses during recoil escape from the source, transmission to the collection assembly and retention within it, and therefore represents the predicted rate of $^{235m}U$ nuclei successfully collected per unit source area. These rates provide a measure of the expected recoil supply to the collection assembly during DICE 2.0 recoil-collection for each source. The associated uncertainty was calculated by standard propagation of the statistical uncertainty in the total collection efficiency prediction, source area uncertainty and source activity uncertainty.

For the experimental $^{235m}U$ recoil-collections, the collection assembly was positioned beneath the recoil-ion source as described in Section 2. All eight sources listed in Table 1 were used for $^{235m}U$ recoil-collection. Each collection was performed for approximately three hours, using a new foil for each collection. Repeat collections were performed for selected sources to assess reproducibility of the subsequent $^{235m}U$ deexcitation measurements.

Additionally, to assess the sensitivity of DICE 2.0 to variations in the $^{235m}U$ half-life based on chemical environment, repeat collections from source 12 were performed, but replacing the Ti foil in the collection assembly with different host materials. All host materials were 25 µm in thickness and were selected based on their availability. Some host materials had been stored for extended periods, and were washed with deionised water, acetone and isopropanol before mounting in the collection assembly. All host materials were visually inspected to ensure there were no visible surface defects or contaminants. Since recoils can be implanted in both the host and the surrounding assembly components, and the $^{235m}U$ nuclear half-life depends on its chemical environment [6–10], the measured electron signal can contain contributions from several materials. A separate blank collection, performed without a host material, was used to characterise the contribution from the supporting assembly components.

These tests were performed to assess the potential of DICE 2.0 for future investigations into variations in the $^{235m}U$ half-life arising from its chemical environment. The host material specifications are summarised in Table 2. Predicted collection efficiencies were not determined for the alternative host materials since simulations reported in [17] were performed using Ti as the host material. Determination of material-specific collection efficiencies would require further simulations varying the host material. Consequently, IC-electron-detection efficiencies were not determined for the alternative host materials in this work.

**Table 2:** Specifications of the host materials used to assess the sensitivity of DICE 2.0 to variations in the $^{235m}U$ half-life in different chemical environments. A dash (—) indicates unavailable information.

| Host material | Provider | Purity |
| --- | --- | --- |
| Zr | Goodfellow GmbH (2020) | 99.2 % |
| Ti | HMW GmbH (2025) | 99.6 % |
| Al | Goodfellow GmbH (1976) | 99.5 % |
| Re | Ventron GmbH (< 1985) | 99.99 % |
| Ni | — | > 99 % |

To determine the $^{235m}U$ activity remaining in the collection assembly at the end of each collection period, the accumulation and radioactive decay of $^{235m}U$ during collection were accounted for using the two-member Bateman equation. Assuming that no $^{235m}U$ was initially present in the collection assembly, the reference $^{235m}U$ activity in the collection assembly at the end of collection, $A_{\mathrm{U}}^{\mathrm{ref}}$, was calculated using Eq. (1) for the idealised case of 100 % total recoil-collection efficiency. This assumes that every $^{235m}U$ recoil produced in the source escapes the source layer, is transmitted to the collection assembly and is retained within it.

$$A_{\mathrm{U}}^{\mathrm{ref}}(t) = A_{\mathrm{Pu}}^{\mathrm{meas}}(0) \frac{\lambda_{\mathrm{U}}}{\lambda_{\mathrm{Pu}} - \lambda_{\mathrm{U}}} \left( \exp^{-\lambda_{\mathrm{U}} \Delta t} - \exp^{-\lambda_{\mathrm{Pu}} \Delta t} \right) \tag{1}$$

where $\lambda_{\mathrm{Pu}}$ and $\lambda_{\mathrm{U}}$ are the decay constants of $^{239}Pu$ and $^{235m}U$, respectively, and $\Delta t$ is the collection duration. The $^{239}Pu$ activity at the start of collection, $A_{\mathrm{Pu}}^{\mathrm{meas}}(0)$, was taken from the source activity measurement and decay correction described in [13]. The predicted total $^{235m}U$ recoil-collection efficiency, $\eta_{\mathrm{collect}}$, accounts for the combined losses through the recoil collection process. Multiplying the reference activity by this efficiency gives the predicted $^{235m}U$ activity remaining in the collection assembly at the end of collection, $A_{\mathrm{U}}(t)$, as given by Eq. (2).

$$A_{\mathrm{U}}(t) = \eta_{\mathrm{collect}}(T) \times A_{\mathrm{U}}^{\mathrm{ref}}(t) \tag{2}$$

### *3.3. $^{235m}U$ nuclear half-life measurements and internal-conversion electron-detection efficiency*

After $^{235m}\mathrm{U}$ collection, the implanted assembly was transferred under vacuum to the particle-detection chamber, positioned in front of the MCP, and measurement started. The transfer time was recorded to correct for decay losses. During $^{235m}\mathrm{U}$ deexcitation to the $^{235}\mathrm{U}$ ground state, the IC-electrons leaving the assembly and detected by the MCP were counted. Counts were accumulated in 10 s intervals for approximately 20 h to characterise both decay and long-duration background behaviour. Blank measurements and repeat measurements were used to assess background and system stability over time, as well as reproducibility.

The decay region extended from the start of counting to six $^{235m}\mathrm{U}$ half-lives after the end of collection, while data acquired after fifteen half-lives were used to characterise the background. The count rate at time $t$, $R(t)$, was described by an exponential decay function with an additive background [19], as given by Eq. (3):

$$R(t) = R(0)\exp\left[-ln2\frac{t}{t_{1/2}}\right] + B(t) \tag{3}$$

where $R(0)$ is the initial detected IC-electron count rate extrapolated to the end of collection ($t = 0$), accounting for decay losses during the measured transfer time, $t_{1/2}$ is the $^{235m}\mathrm{U}$ nuclear half-life, and $B(t)$ is the background count rate. The expected number of counts in each counting interval was obtained by integrating the count-rate function over the actual counting interval, accounting for detector dead-time losses [19]. The decay and background regions were fitted simultaneously to the raw experimental counts using Poisson maximum-likelihood estimation. An initial fit of the decay and background regions was used to identify and exclude any individual outliers and periods of anomalous counting behaviour, after which the model was refitted. Fit quality was assessed from the Poisson deviance and residual diagnostics. Parameter uncertainties were obtained from the covariance matrix evaluated at the optimum, incorporating the statistical uncertainty associated with the background estimation.

The measured deexcitation signal represents the combined contribution from $^{235m}\mathrm{U}$ nuclei implanted in the different collection-assembly materials. Although the half-life of $^{235m}\mathrm{U}$ is known to depend on its local chemical environment [6–10], the individual material contributions cannot be distinguished using the single-exponential model described by Eq. (3). This single-exponential model therefore provides an effective half-life for the collected population under the measurement conditions.

For the different host material measurements, the single-exponential model was used to obtain the effective $^{235m}U$ half-life of the combined materials, and a two-component exponential model was additionally used to separate the contributions from the host material and supporting assembly components. As in the single-exponential model, an additive background was included in the fit. The decay contribution from the supporting assembly components was characterised independently by fitting the blank assembly measurement, performed without a host material, using the single-exponential model. The half-life associated with this contribution was then used to constrain one of the two exponential components through simultaneous fitting of the blank and host material measurements, allowing the host material contribution to be estimated.

Due to the similar half-lives of the two decay components, an additional constraint was introduced on their relative contributions to the measured decay signal. Based on the fraction of $^{235m}U$ nuclei implanted in the supporting assembly components obtained from the Geant4 simulations (Section 4.1), their fractional contribution to the initial IC-electron count rate was constrained to 0.525, with an assumed standard uncertainty of 0.05, based on differences in recoil implantation fractions between the investigated host materials (to be published elsewhere). Since the simulations did not account for IC-electron escape and detection, the implantation fraction was used as an approximation to the detected signal fraction. The sensitivity of the fitted half-lives to the assumed fraction and its uncertainty was therefore investigated. Parameter uncertainties obtained from the fitted covariance matrix were further assessed using profile likelihood and parametric bootstrap simulations. The bootstrap-derived uncertainties were adopted for the host material half-life and initial count rate, accounting for correlations between the estimated host material half-lives arising from the common blank assembly measurement and the shared Geant4-based constraint. Repeat measurements obtained from recoil collections using source 12 were performed using the generic Ti-foil host material collection assembly. The two-component exponential model was additionally applied to these measurements to assess the reproducibility of the extracted Ti-host $^{235m}U$ half-life.

Half-life measurements from repeated recoil collections using the same $^{239}Pu$ source and host material were first combined to obtain source-level half-lives. Inverse-variance weighted means were used for measurements with independent uncertainties, while generalised least squares was used where measurements shared common uncertainty contributions. Measurements exhibiting substantial anomalous behaviour were excluded from the combined determinations. The adopted uncertainty, $\sigma_{\mathrm{a,}}$ was assigned following the guidance for ENSDF nuclear-data evaluations [20–21]. Where systematic uncertainties are not independently quantified, this guidance recommends that the adopted uncertainty should not be smaller than the smallest individual experimental uncertainty. Accordingly, the adopted uncertainty was calculated using Eq. (4).

$$\sigma_{\mathrm{a}} = \max\left(\sigma_{\mathrm{int}}, \sigma_{\mathrm{ext,}} \sigma_{\mathrm{min}}\right) \tag{4}$$

where the internal uncertainty, $\sigma_{\mathrm{int}}$ is the statistical uncertainty of the combined half-life, and $\sigma_{\mathrm{min}}$ is the smallest uncertainty associated with the individual half-life measurements included in the combination. The external uncertainty, $\sigma_{\mathrm{ext,}}$ was calculated by scaling the internal uncertainty by the Birge ratio [22]. This procedure accounts for statistical inconsistency between measurements while preventing an unjustified reduction in the adopted uncertainty through averaging. Statistical significance in pairwise half-life comparisons between host materials was assessed at the 5 % significance level, accounting for multiple comparisons.

The fitted $^{235m}\mathrm{U}$ IC-electron count rate, $R(0)$, represents the detected electron count rate extrapolated to the end of collection. The predicted $^{235m}\mathrm{U}$ activity on the collection assembly at the end of collection, $A_{\mathrm{U}}(t)$, from Eq. (2) was used as the reference activity in the ideal case of 100 % IC-electron detection, $A_{\mathrm{U}}^{\mathrm{ref}}(0)$. The ratio of the fitted initial electron count rate to this reference activity gives the overall $^{235m}\mathrm{U}$ IC-electron-detection efficiency, $\eta_{\mathrm{det}}$, given by Eq. (5).

$$\eta_{\mathrm{det}} = \frac{R(0)}{A_{\mathrm{U}}^{\mathrm{ref}}(0)} \tag{5}$$

The resulting detection efficiency represents the combined probability of IC-electron escape from the collection assembly material, transport to the MCP, and successful MCP detection. These components were not independently simulated here.

## 4. Results and discussion

### *4.1. $^{235m}U$ recoil-collection and efficiency prediction*

The fitted thickness-dependent efficiency functions reported in [17] for $^{235m}\mathrm{U}$ recoil escape, transmission, and retention, together with the total collection efficiency, were evaluated at the $^{239}\mathrm{Pu}$ layer thicknesses of the eight experimental sources listed in Table 1. The resulting predicted component and total collection efficiencies for each source are summarised in Table 3. The underlying $^{235m}U$ escape, transmission and retention efficiency functions fitted to Geant4 data and plotted as a function of source thickness, together with their evaluations at the experimental source thicknesses, are shown in Figures S1–S2 of the Supplementary Information. The total $^{235m}U$ recoil-collection efficiency function fitted to Geant4 data, and its predicted values at the experimental source thicknesses are shown in Figure 3. The predicted total collection efficiency decreases from 17.8(11) % for 24.0(16) nm thick sources to 5.00(54) % for 89(7) nm thick ones. This reduction is driven by the decrease in recoil escape efficiency, which falls from 32.6(22) % to 8.86(89) % over the same thickness range. In contrast, the transmission efficiency remains effectively constant at 92.6(3) %, while the retention efficiency increases only slightly, from 59.2(7) % to 61.0(7) %. Consequently, the predicted thickness dependence of total $^{235m}U$ collection is governed primarily by transport through the $^{239}Pu$ source layer, rather than by changes in transmission to or retention within the collection assembly.

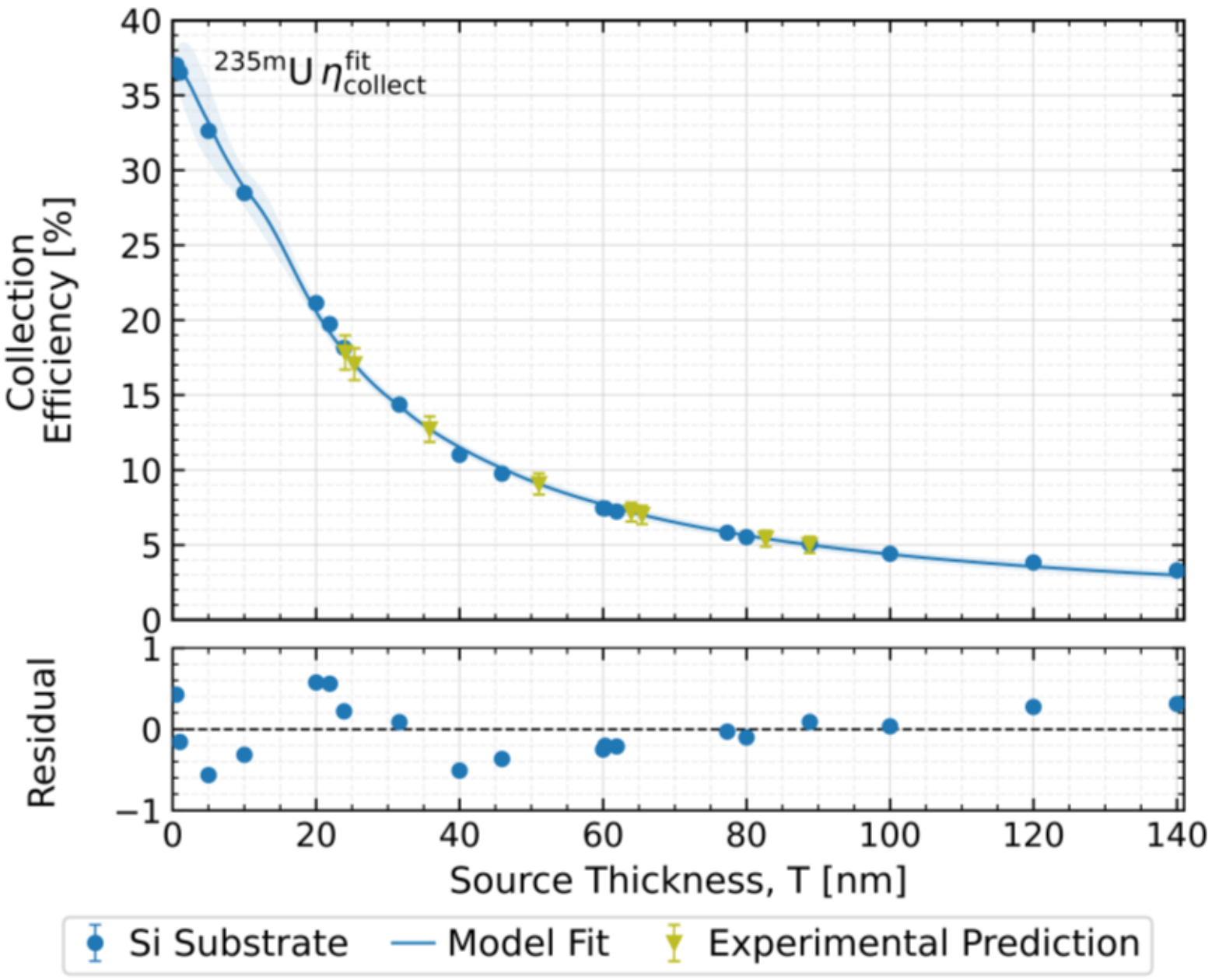

**Figure 3:** Total $^{235m}U$ recoil-collection efficiency as a function of $^{239}Pu$ source thickness for a Si substrate. The simulated total collection efficiencies, corresponding fitted function, residuals and $\pm 1\sigma$ predictive uncertainty bands are reported in [17]. The total collection efficiency function was obtained as the product of the fitted escape, transmission, and retention efficiency functions. The shaded bands represent the $\pm 1\sigma$ predictive uncertainty, combining propagated fitted-parameter uncertainty and residual scatter. The lower panel shows the residuals between the simulated efficiencies and the fitted function. Triangles indicate the predicted total collection efficiencies obtained by evaluating the fitted function at each experimental $^{239}Pu$ source thickness used in the DICE 2.0 measurements. Their error bars represent the total $1\sigma$ uncertainty, including fitted-parameter uncertainty, residual scatter and propagation of the experimental source-thickness uncertainty.

**Table 3:** Predicted $^{235m}U$ recoil escape, transmission, retention, and total collection efficiencies for the eight $^{239}Pu$ sources used in the DICE 2.0 measurements. Predictions were obtained by evaluating the corresponding thickness-dependent efficiency functions reported in [17] at each source-layer thickness. Source identifiers follow the nomenclature in [13]. The suffix “a” denotes a Ti substrate, while “b” denotes an oven-dried source. Sources without a suffix were deposited on Si substrates and dried in air.

| Source ID | Thickness [nm] | Escape efficiency [%] | Transmission efficiency [%] | Retention efficiency [%] | Collection efficiency [%] |
| --- | --- | --- | --- | --- | --- |
| 1 | 24.0(16) | 32.6(22) | 92.6(3) | 59.2(7) | 17.8(11) |
| 2a | 25.3(17) | 31.1(20) | 92.6(3) | 59.3(7) | 17.1(11) |
| 5b | 35.8(24) | 22.8(15) | 92.6(3) | 60.3(7) | 12.7(9) |
| 9b | 51(3) | 16.1(12) | 92.6(3) | 60.8(7) | 9.07(71) |
| 12 | 64(4) | 12.7(11) | 92.6(3) | 61.0(7) | 7.19(63) |
| 13 | 65(4) | 12.4(10) | 92.6(3) | 61.0(7) | 7.00(61) |
| 16b | 83(6) | 9.59(86) | 92.6(3) | 61.0(7) | 5.42(53) |
| 17a | 89(7) | 8.86(89) | 92.6(3) | 61.0(7) | 5.00(54) |

The predicted total $^{235m}U$ recoil-collection efficiencies in Table 3 were combined with the measured source activities and active source areas reported in [13] to calculate the corresponding $^{235m}U$ recoil-collection rates. Figure 4 shows the resulting area-normalised rates as a function of source thickness. The rates account for losses during recoil collection, and therefore represent the predicted rate of $^{235m}U$ recoil nuclei successfully collected in the assembly rather than the rate of recoils escaping the source alone. The predictions reflect the combined influence of increasing $^{239}Pu$ activity per unit area with source thickness and decreasing total recoil-collection efficiency, driven primarily by the reduction in recoil escape efficiency. Although eight sources from the set of $^{239}Pu$ sources characterised in [13] were selected for the DICE 2.0 measurements, collection rates were predicted for the full set to illustrate the broader thickness dependence and make the source-thickness range corresponding to the maximum area-normalised collection rate more apparent, as shown in Figure 4. The eight sources used for the DICE 2.0 measurements are highlighted separately in red. For recoil-collection with DICE 2.0, $^{239}Pu$ recoil-ion sources with thicknesses of approximately 45–55 nm are predicted to provide the highest recoil-collection rates per unit area.

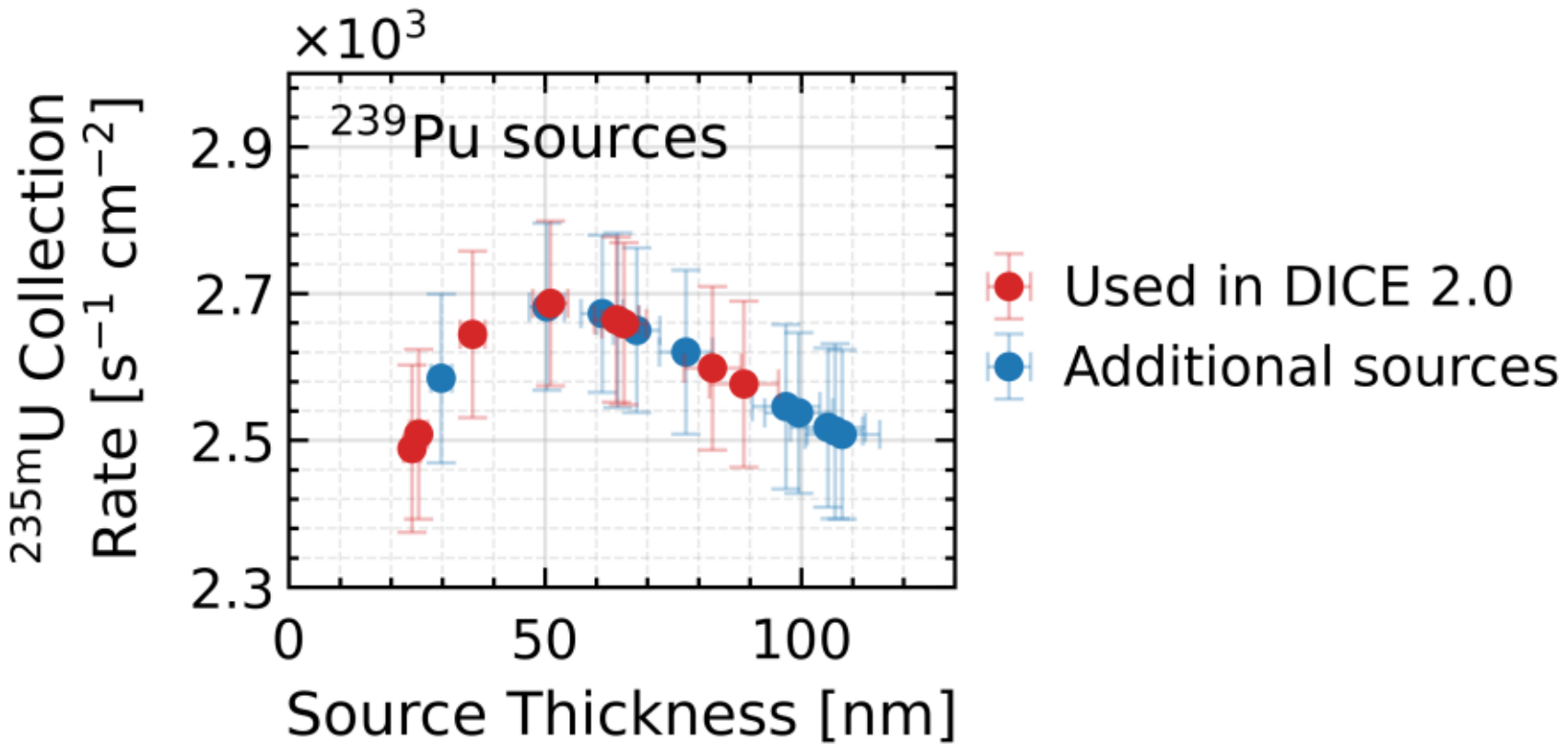

**Figure 4:** Area-normalised $^{235m}$U recoil-collection rates as a function of $^{239}$Pu source-layer thickness for the Si- and Ti-backed sources characterised in [13]. Rates were calculated using the measured $^{239}$Pu source activities and active source areas reported in [13], together with the predicted total collection efficiencies obtained from the thickness-dependent function reported in [17]. The Si-substrate $^{235m}$U efficiency function was applied to both substrate types, as discussed in Section 3.2. Red markers indicate the eight sources used for the DICE 2.0 measurements (from Table 1), while blue markers represent additional characterised sources from [13]. The rates represent the predicted number of $^{235m}$U recoils successfully collected per unit source area in DICE 2.0. The rate uncertainty was calculated by standard propagation of the source area and activity uncertainties and the statistical uncertainty in the total collection efficiency prediction.

In addition to providing the data used to predict the number of recoils collected within the collection assembly, the Geant4 simulations reported in [17] also provide information on the individual components of the collection assembly into which the collected $^{235m}$U recoils were implanted. This implantation analysis was performed separately using the individual simulated recoil trajectories and their endpoints, rather than the fitted thickness-dependent efficiency functions. Using the available Si-substrate $^{235m}$U simulations, the resulting implantation-depth distributions were averaged over the experimentally relevant $^{239}$Pu source-thickness range and are shown in Figure 5, separated by collection assembly component, with individual percentages rounded independently. (see Figure 2). Approximately 48 % of collected recoils are implanted in the titanium foil, 34 % in the upper aluminium disc, 18 % in the upper plastic disc and 1 % in the steel screw assembly. No recoil was implanted in assembly components below the Ti foil. The overall mean projected implantation depth is 8.98(3) nm. The corresponding mean depths are 6.26(2) nm in titanium, 7.74(3) nm in aluminium, 18.8(1) nm in plastic and 5.61(10) nm in the steel screw assembly. The plastic component therefore contributes a substantially deeper implantation distribution than the metallic components, with the mean-depth ordering steel < Ti < Al < plastic. These distributions depend on the recoil energy and direction at assembly entry, as well as subsequent collision kinematics, particularly the mass ratio between the recoil-ion and target atoms in each assembly material, which influences energy transfer and scattering [17,23]. Comparable implantation behaviour within the collection assembly was also observed for $^{224}$Ra recoils, and in the additional simulations using alternative physics models for recoil transport [17]. These results support the conclusion that retained recoils become implanted within the assembly materials rather than simply deposited at their surfaces.

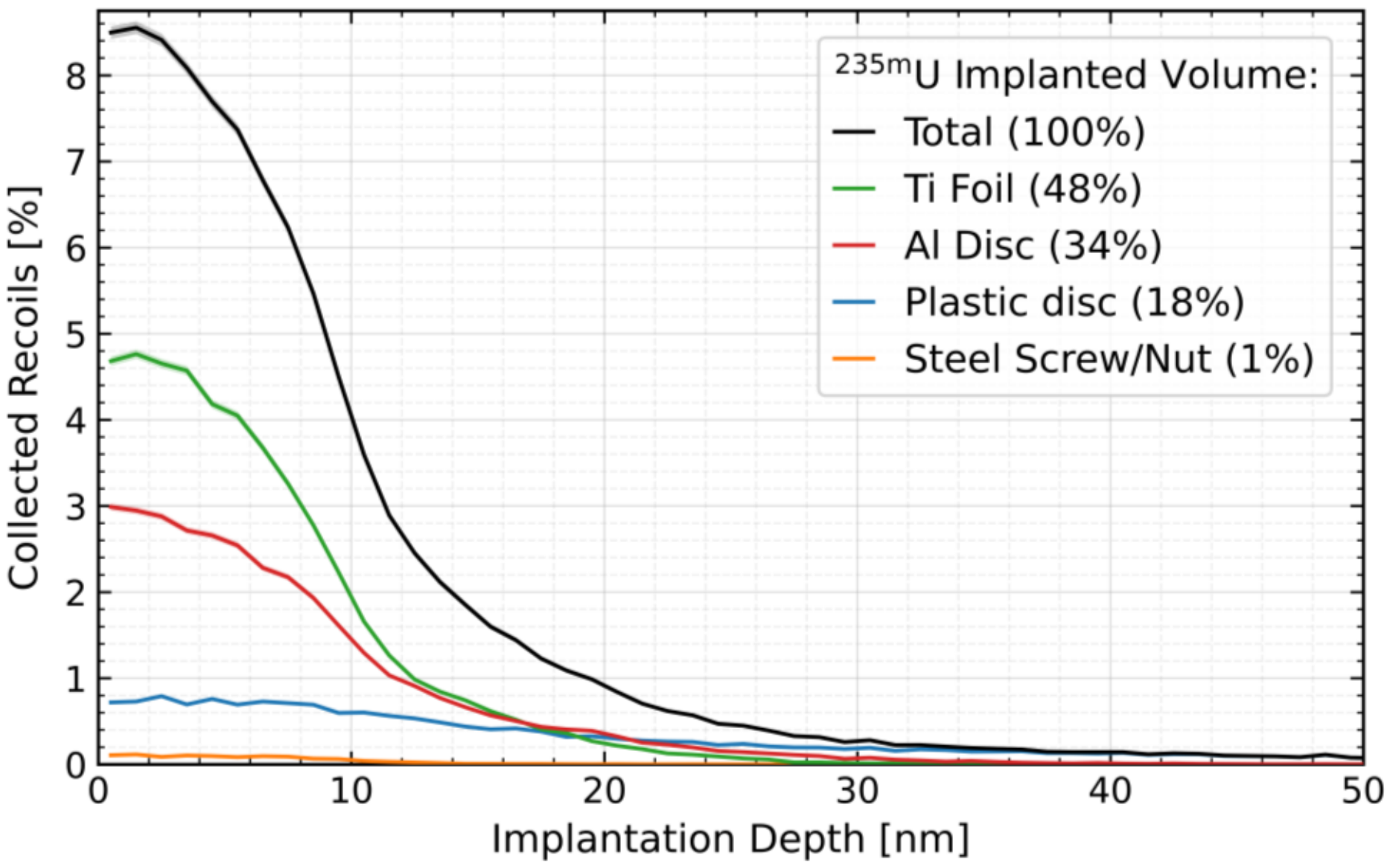

**Figure 5:** Simulated projected implantation-depth distributions of $^{235m}$U recoils collected in the collection assembly, separated by assembly component. The distributions are derived directly from individual Geant4 $^{235m}$U recoil histories using the Si-substrate $^{235m}$U simulations reported in [17] and averaged over the $^{239}$Pu source-thickness range relevant to the DICE 2.0 measurements. The curves show the fraction of collected $^{235m}$U recoil histories in each 1 nm projected-implantation-depth bin. The shaded bands represent Wilson confidence intervals. Implantation depth is defined as the absolute assembly entry-to-endpoint separation along the dominant axis of the initial recoil direction. The individual percentages were rounded independently.

The $^{235m}$U recoil implantation-depth result is relevant to the subsequent $^{235m}$U IC-electron measurements because the $^{235m}$U recoils are embedded within several collection materials rather than remaining at the assembly surface. This implanted assembly is then placed in front of the MCP for $^{235m}$U IC-electron detection. The emitted IC-electrons have a structured, low-energy spectrum, with contributions from different electronic states rather than a single monoenergetic energy [5–7]. Their kinetic energies are only a few tens of electronvolts, and they are therefore strongly attenuated when travelling through solid material. Consequently, the probability of an emitted electron escaping the assembly depends on its implantation location, the surrounding material and the distance to the nearest exposed surface. The different implantation-depth distributions predicted for the titanium, aluminium, plastic and steel components may therefore influence the corresponding probabilities of IC-electron escape. The Geant4 simulations analysed here from [17] tracked the $^{235m}U$ recoil-ions and their implantation but did not track the subsequent IC-electron emission or transport. The possible influence of implantation location on electron escape therefore remains qualitative. Although the collection assembly materials and geometry remain unchanged between experimental measurements, the source thickness can influence the energy and entry-direction distributions of recoils reaching the assembly, thereby changing their subsequent implantation locations.

This thickness dependence is demonstrated directly by the per-recoil Geant4 analysis in Figure 6, which shows the mean projected implantation depth of retained $^{235m}U$ recoils at each simulated $^{239}Pu$ source thickness, resolved by collection assembly component and for the overall assembly. For all components, the mean implantation depth decreases with increasing source thickness. The greatest implantation depths occur for the thinnest source layers, followed by a relatively rapid decrease as the source thickness increases, before approaching a plateau at ~ 25–35 nm. This behaviour is consistent with the progressive energy loss of recoils during transport through the $^{239}Pu$ layer: as the source thickens, the population reaching the collection assembly has, on average, lost more kinetic energy and consequently travels a shorter distance within the assembly before stopping. A similar decrease followed by a plateau in mean recoil energy at source escape with increasing source thickness was observed in the $^{224}Ra$ transport simulations reported in [17]. The corresponding change in implantation depth provides a potential physical explanation for how source thickness can influence the escape probability of subsequent IC-electrons, even when the collection and detection geometry is unchanged.

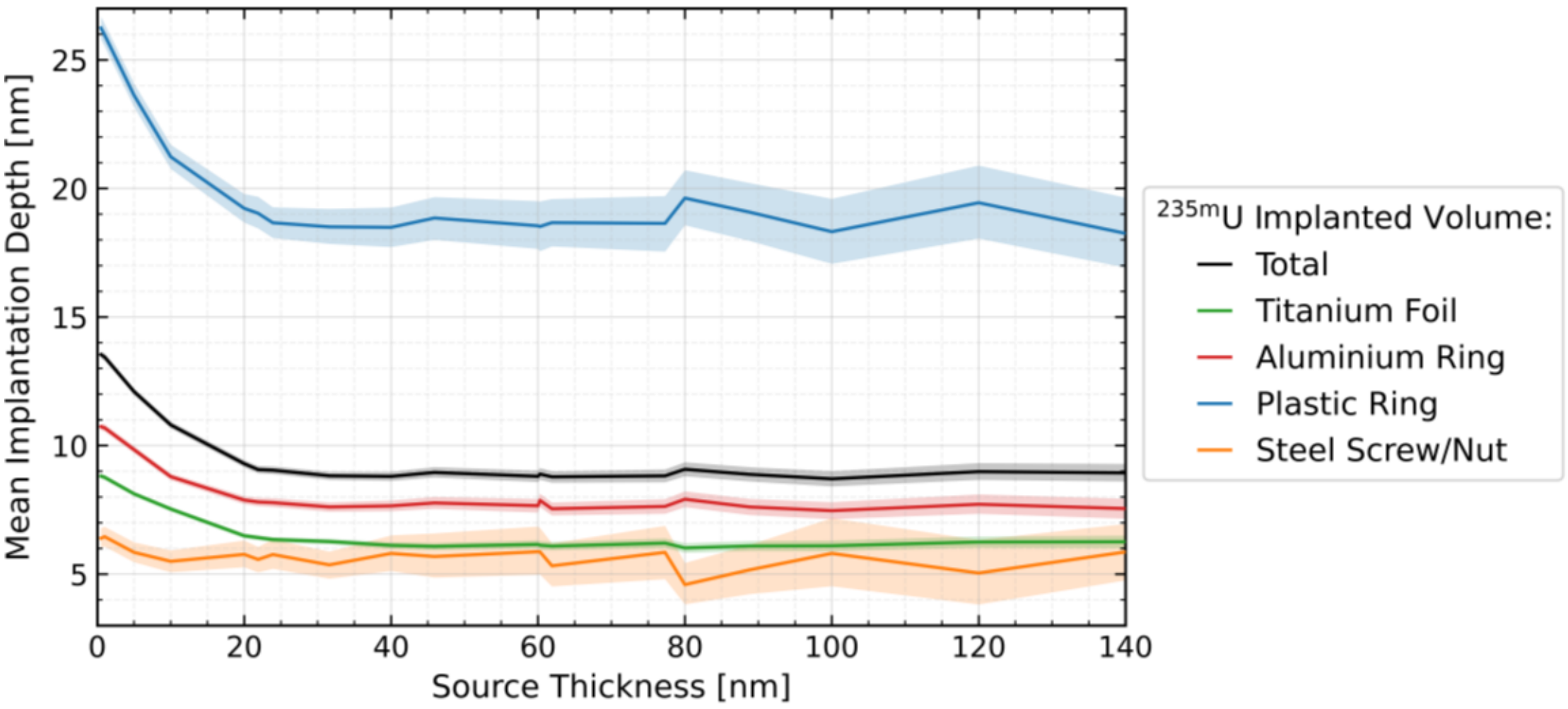

**Figure 6:** Mean simulated $^{235m}$U recoil implantation depth upon retention in the collection assembly, separated by assembly component, as a function of $^{239}$Pu source thickness. The data are derived directly from the Geant4 recoil histories, using the available Si-substrate $^{235m}$U simulations from [17]. The curves show the event-weighted mean implantation depth for each assembly component, alongside the total mean implantation depth obtained by combining all components. The shaded bands represent 95 % confidence intervals obtained through non-parametric bootstrap resampling of the event-level implantation depths. Implantation depth is defined as the absolute entry-to-endpoint separation along the dominant axis of the initial recoil direction.

Implantation within the collection materials is also important for interpreting the measured $^{235m}$U nuclear half-life, since previous studies have demonstrated its dependence on the local chemical environment [6–10]. As the collected recoils become implanted within several assembly materials, the measured deexcitation signal contains contributions from different implantation environments. Consequently, the effective $^{235m}$U half-life obtained using the single-exponential model characterises the combined material conditions of the collection assembly rather than those of an individual host material. The estimation of the host-associated half-lives is discussed in Section 4.2.

### *4.2. $^{235m}$U nuclear half-life measurements and internal-conversion electron detection efficiency*

Following $^{235m}$U collection, the implanted collection assembly was transferred under vacuum to the particle-detection chamber and positioned in front of the MCP, as described in Sections 2 and 3. The transfer time was recorded to correct for radioactive decay before electron counting began. For analysis of the electron-counting results, the background regions, typically containing several thousand data points and up to ~ 22,000 points for the longest measurements, were used to characterise the background. These regions showed generally stable fitted count rates of ~ 1.25–1.44 cps. The background deviance residuals were broadly consistent with Poisson counting fluctuations, with a mean of -0.05(1), a standard deviation of 1.03(1), and negligible correlation between consecutive residuals. The background model therefore adequately reproduced the observed counting fluctuations, supporting its use for background extrapolation into the decay region.

The measured decay curves were well described by the single-exponential model with an additive background (an example is shown in Figure 7). One measurement, performed using source 17a, exhibited anomalous counting behaviour. The titanium substrate of this source was visibly deformed, as shown in Figure S3 of the Supplementary Information, which may have affected the escaping recoil angular distributions and, consequently, the relative recoil-implantation fractions and depths within the different collection-assembly materials. This measurement was retained for completeness but excluded from the combined half-life determinations, IC-electron detection efficiency interpretations, and following statistical assessments. The remaining measurements yielded a mean reduced Poisson deviance of 1.05(1). The fitted deviance residuals showed no substantial asymmetry or systematic deviation, with a mean residual of -0.04(1), standard deviation of 1.03(1), average skewness of 0.03(3), and excess kurtosis of -0.01(9). No individual data points or periods of anomalous counting behaviour were excluded from these measurements. The good agreement between the measured decay curves and the single-exponential model indicates that this description adequately characterises the combined $^{235m}U$ deexcitation signal. Small differences between the individual material-dependent decay constants cannot be excluded by the single-exponential fits, but their contributions cannot be independently resolved using this model.

The three repeat measurements using source 12 gave half-lives of 26.28(7), 26.08(6) and 26.23(6) min. These were mutually consistent, giving an inverse-variance weighted mean of 26.194(37) min. The agreement between these measurements supports the repeatability of the half-life determination using the same recoil-ion source. The seven independent source-level measurements were combined using an inverse-variance weighted mean, giving an overall effective $^{235m}U$ half-life of 26.126(27) min. The measurements were statistically consistent, with a reduced chi-squared of 0.94. In accordance with the conservative uncertainty treatment adopted for the nuclear-data evaluation, the final uncertainty was not taken to be smaller than the smallest individual source-level uncertainty [20–21]. The resulting effective half-life is therefore 26.126(62) min. This result is consistent with the literature value of 26.06(8) min reported for $^{235m}U$ from $UO_3$ layers [10]. It is also consistent with the preliminary DICE prototype $^{235m}U$ half-life of 26.2(4) min with the same collection assembly [12]. The DICE 2.0 result therefore reduces the half-life uncertainty by a factor of 6.5 compared with the prototype result. As discussed in Section 4.1, the measured value characterises the combined material conditions of $^{235m}U$ within the DICE 2.0 collection assembly, rather than representing a half-life pertaining to a single host material. The reproducibility of the half-life measurements using the same and different thickness recoil-ion sources, and the absence of systematic drift support the stability of the DICE 2.0 counting, background and decay-fitting procedure.

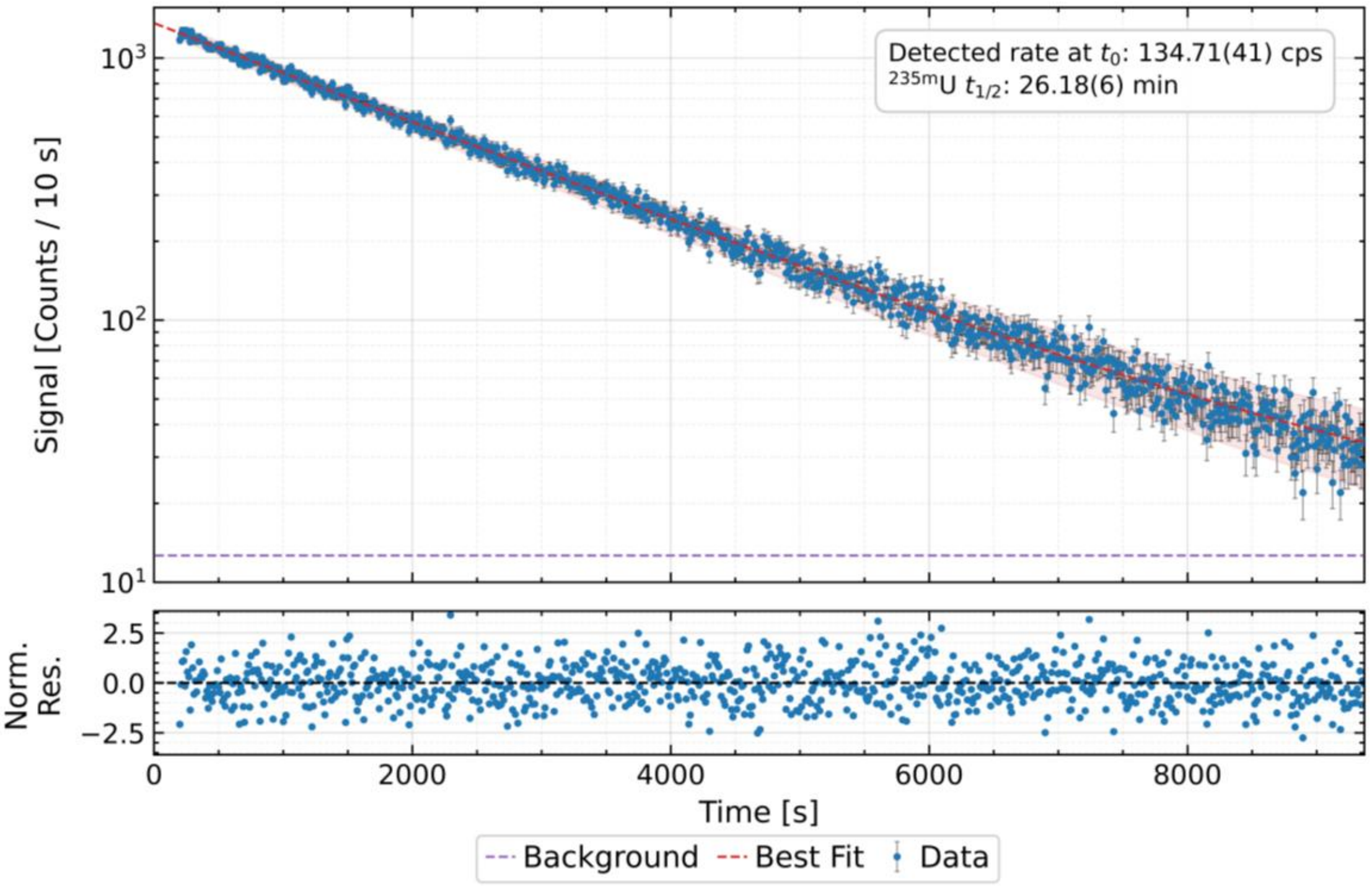

**Figure 7:** Representative $^{235m}U$ deexcitation curve measured using DICE 2.0. Measured count data are shown as points with pointwise uncertainties calculated from Poisson counting statistics. The red dashed line represents the fitted exponential decay including the background contribution, while the purple dashed line represents the fitted background alone. The count rate is displayed on a logarithmic scale. The shaded region indicates the 95 % prediction band, incorporating fitted-parameter uncertainty and Poisson counting fluctuations. The lower panel shows the normalised residuals between the measured and predicted counts.

The overall IC-electron detection efficiencies, determined as the ratio of the fitted initial IC-electron count rate to the predicted $^{235m}U$ activity at $t = 0$ (as described in Section 3.3), are summarised in Table 4. These values represent the combined probability of an IC-electron escaping the collection assembly, reaching the MCP and producing a detected signal. Since the normalisation uses the model-predicted $^{235m}U$ collection activity, the absolute detection-efficiency values depend on the predicted recoil-collection efficiencies. The measured efficiencies range from 0.85(8) % to 1.54(16) % across the seven eligible sources. The three repeat measurements of source 12 gave efficiencies of 1.47(16), 1.43(16) and 1.45(16) %, respectively, which were mutually consistent and gave a combined efficiency of 1.45(16) %, accounting for the common uncertainty contributions from the predicted $^{235m}U$ collection activity. The two thinnest sources, with thicknesses of 24.0(16) and 25.3(17) nm, gave statistically consistent efficiencies, with an inverse-variance weighted mean of 0.89(6) %. Similarly, the four thicker sources, with thicknesses between 51 and 83 nm, gave mutually consistent efficiencies, yielding a weighted mean of 1.48(8) %. The intermediate-thickness source, at 35.8(24) nm, gave an efficiency of 1.27(12) %, lying between these two groups. The measured efficiencies therefore exhibit an increase with source thickness, from approximately 0.9 % for the two thinnest sources to approximately 1.5 % for the thicker sources, before appearing to approach a plateau. This behaviour is qualitatively consistent with the implantation-depth dependence on source thickness shown in Figure 6. The simulations predict that the mean implantation depth decreases rapidly with increasing $^{239}Pu$ source thickness before approaching a plateau at approximately 25–35 nm. As the mean implantation depth decreases, the distribution of material path lengths that emitted IC-electrons must traverse to escape the assembly may also change, potentially increasing their probability of reaching the MCP. This correspondence suggests that the source-thickness dependence of the measured detection efficiency may be influenced by changes in the recoil-implantation distribution and the subsequent probability of IC-electron escape. Throughout the measurements, the collection assembly materials and geometry, source-to-assembly separation, assembly-to-MCP distance and MCP operating conditions were kept constant. The observed source-to-source variation is therefore unlikely to arise from changes in the collection or detection configuration.

**Table 4:** Measured effective $^{235m}U$ nuclear half-lives and overall internal-conversion (IC) electron detection efficiencies for $^{235m}U$ recoils collected from $^{239}Pu$ recoil-ion sources using DICE 2.0. The half-life and detection efficiency reported for source 12 represent combinations of three repeat measurements, accounting for shared

uncertainties where applicable. Source 17a was excluded from the combined half-life determinations and interpretation of the IC-electron detection efficiencies owing to anomalous counting behaviour. All source-level results are retained in the table for completeness. Source identifiers follow the nomenclature in [13]. The suffix “a” denotes a Ti substrate, while “b” denotes an oven-dried source. Sources without a suffix were deposited on Si substrates and dried in air.

| Source ID | Thickness [nm] | Effective $^{235m}U$ half-life [min] | IC-electron detection efficiency [%] |
| --- | --- | --- | --- |
| 1 | 24.0(16) | 26.11(9) | 0.93(9) |
| 2a | 25.3(17) | 26.04(10) | 0.85(8) |
| 5b | 35.8(24) | 26.12(7) | 1.27(12) |
| 9b | 51(3) | 26.02(7) | 1.54(16) |
| 12 | 64(4) | 26.19(6) | 1.45(16) |
| 13 | 65(4) | 26.18(6) | 1.42(16) |
| 16b | 83(6) | 26.16(6) | 1.52(18) |
| 17a | 89(7) | 26.33(9) | 1.31(17) |

Although the agreement between these trends supports implantation-profile effects as a possible contributor to the measured efficiency variation, a quantitative relationship has not yet been established. In particular, Figure 6 presents mean projected implantation depths rather than the full distribution of electron path lengths to the assembly surfaces. Furthermore, because the absolute IC-electron detection efficiencies are normalised using the simulated-predicted $^{235m}U$ collection activity, their thickness dependence does not constitute an independent experimental validation of the recoil-transport or implantation-depth predictions. A dedicated low-energy electron-transport simulation using the thickness-dependent implantation distributions would be required to quantify the contribution of electron escape and distinguish it from subsequent electron transport to, and detection by, the MCP.

Furthermore, measurements were performed using different collection host materials to assess the sensitivity of DICE 2.0 to variations in the $^{235m}U$ half-life arising from changes in the implantation environment. Collections were performed using the same 64(4) nm $^{239}Pu$ recoil-ion source (source 12), allowing the influence of the host material to be investigated while maintaining the recoil-ion source characteristics and collection and detection geometries. The resulting effective half-lives obtained using the single-exponential model are presented in Table 5, ranging from 26.02(6) min for Zr to 26.49(6) min for Re. The five host-dependent half-lives were statistically inconsistent with a common half-life. Pairwise comparisons, given in Table S1 of the Supplementary Information, revealed particularly significant differences between Zr and Al (5.49 $\sigma$) and Zr and Re (5.74 $\sigma$). These differences remained statistically significant following correction for multiple comparisons, demonstrating the sensitivity of DICE 2.0 to changes in the host material. As discussed in Section 4.1, a substantial fraction of the $^{235m}U$ recoils is implanted within the supporting collection-assembly materials rather than the host material itself. Consequently, the effective half-lives obtained using the single-exponential model characterise the combined material conditions of the collection assembly rather than the individual host materials.

**Table 5:** Effective $^{235m}U$ half-lives obtained using the single-exponential model and host-associated half-lives estimated using the constrained double-exponential model for recoils collected from the 64(4) nm thickness $^{239}Pu$ recoil-ion source (source 12) using DICE 2.0. The Ti results represent combinations of three repeat measurements, accounting for shared uncertainties where applicable and adopting the conservative uncertainty treatment described in Section 3.3. The blank measurement was performed without a host material and was used to constrain the supporting-assembly contribution in the double-exponential analysis. Pauling electronegativity values were obtained from [24].

| Host material | Effective $^{235m}U$ half-life [min] | Host-associated $^{235m}U$ half-life [min] | Pauling electronegativity |
| --- | --- | --- | --- |
| Zr | 26.02(6) | 26.01(16) | 1.33 |
| Ti | 26.19(6) | 26.38(22) | 1.54 |
| Ni | 26.35(10) | 26.71(22) | 1.91 |
| Al | 26.48(6) | 26.96(18) | 1.61 |
| Re | 26.49(6) | 26.99(17) | 1.90 |
| Blank | 26.03(9) | — | — |

To investigate the half-life contribution associated with the host material, the constrained double-exponential model described in Section 3.3 was applied using the independent measurement performed without a host material and the supporting-assembly fraction estimated from the Geant4 recoil-implantation simulations. The blank collection assembly gave an effective half-life of 26.03(9) min. The resulting host-associated half-life estimates are presented in Table 5. The ordering of the nominal half-lives remained unchanged relative to the single-exponential results, although the differences between host materials increased. The host-associated half-lives ranged from 26.01(16) min for Zr to 26.99(17) min for Re, corresponding to a relative difference of approximately 3.8 %, compared with 1.8 % for the single-exponential results. This behaviour is consistent with the supporting-assembly contribution partially masking the host-dependent variation in the measured deexcitation signal. Accounting for the correlations arising from the shared blank measurement and supporting-assembly fraction constraint, the host-associated half-lives remained statistically inconsistent with a common half-life. The differences between Zr and Al (4.46 $\sigma$) and Zr and Re (4.66 $\sigma$) remained statistically significant following correction for multiple comparisons.

The consistency of the constrained double-exponential analysis was further assessed using the nine eligible measurements performed with Ti host material. The three repeat measurements using source 12 gave Ti-associated half-lives of 26.57(16), 26.13(17) and 26.45(17) min. These were statistically consistent, giving an adopted combined half-life of 26.38(22) min. Across all nine Ti measurements, no statistically significant inconsistency was observed. Combining the seven source-level results using generalised least squares and the conservative uncertainty treatment described in Section 3.3 gave a Ti-associated half-life of 26.21(16) min, with a reduced chi-squared of 0.86. The consistency of the results across different recoil-ion sources supports the reproducibility of the constrained double-exponential analysis. The sensitivity of the host-associated half-life estimates to the supporting-assembly fraction constraint was investigated by varying its central value between 42.5 % and 62.5 % and its assigned standard uncertainty between 2.5 and 20 percentage points. The difference between the Zr- and Re-associated half-lives remained between approximately 0.81 and 1.23 min across the investigated central fraction values. Varying the assigned constraint uncertainty produced relatively minor changes in the central half-life estimates, although the associated uncertainties increased as the constraint was weakened. Overall, these results suggest that the principal host-dependent trends are robust to the investigated constraint configurations, while the absolute host-associated half-life estimates and their uncertainties remain dependent on the assumed supporting-assembly fraction. The statistical uncertainties obtained from the constrained fits were further assessed using profile-likelihood and parametric bootstrap analyses. Across thirteen host material measurements, the bootstrap standard uncertainties and profile-likelihood uncertainties agreed with the covariance-based estimates within approximately 5 %, supporting the reliability of the reported uncertainties. Together with the consistency of the Ti-associated half-life estimates across different recoil-ion sources, these results support the numerical stability and statistical effectiveness of the constrained double-exponential analysis. Nevertheless, the simulated recoil-implantation fractions do not necessarily correspond directly to the detected IC-electron signal fractions. The resulting host-associated half-lives should therefore be interpreted as model-dependent estimates rather than direct determinations of the $^{235m}U$ half-life within individual, chemically well-defined host materials.

Previous measurements by Nève de Mévergnies [8] demonstrated a dependence of the $^{235m}U$ half-life on the electronegativity of the host material. For Ni, half-lives of 25.66(14) and 26.43(40) min were reported following recoil collection under vacuum, corresponding to the lower (2.5–12.5 V) and higher (50–75 V) pulse-height ranges of the proportional counter, respectively. The Ni-associated half-life determined in the present work, 26.71(22) min, is consistent with the latter value. Nève de Mévergnies attributed such pulse-height-dependent variations to differences in the electronic environments of surface and embedded uranium atoms. Subsequent IC-electron spectroscopy measurements [5–7] have identified characteristic primary IC-electron peaks alongside lower-energy contributions attributed to electron scattering and secondary-electron emission [5–6]. It is possible that the agreement with the higher pulse-height half-life reported by Nève de Mévergnies arises from a greater relative contribution of primary IC electrons to the measured deexcitation signal in the present work. The host-associated half-lives exhibit a general tendency to increase with the electronegativity of the host material (Table 5), qualitatively consistent with the observations of Nève de Mévergnies [8]. However, the limited number of investigated host materials, and the uncertainties associated with the implantation environments and separation of the decay contributions preclude a comprehensive assessment of this relationship.

The statistically significant differences observed between host materials demonstrate the potential of DICE 2.0 for investigating the influence of the electronic environment on $^{235m}U$ nuclear deexcitation. Furthermore, the constrained double-exponential analysis enables estimation of the host-associated half-lives despite the mixed-material composition of the collection assembly. Further developments of the collection assembly offer the possibility of establishing more precisely defined implantation environments. In particular, the use of collection assemblies constructed from a single material would remove the need to distinguish contributions from different collection-assembly materials.

# 5. Conclusions

The upgraded Detection of Internal Conversion Electrons (DICE 2.0) apparatus was successfully commissioned and provides an integrated system for collecting $^{235m}U$ recoil-ions from $^{239}Pu$ sources and detecting the low-energy IC-electrons emitted during their subsequent deexcitation. Its three interconnected vacuum chambers and independent transfer rods enable reproducible positioning and rapid transfer of the implanted collection assembly under vacuum, reducing decay losses while preserving the implantation environment.

The thickness-dependent $^{235m}U$ recoil-transport and collection functions reported in [17] were evaluated at the $^{239}Pu$ source-layer thicknesses (24–89 nm) of the eight sources used for the DICE 2.0 measurements. The predicted total $^{235m}U$ recoil-collection efficiency decreases from 17.8(11) % to 5.00(54) % over this thickness range, driven predominantly by the reduction in recoil escape efficiency. Since the extremely long-lived $^{235}U$ ground state prevents direct quantification of the collected $^{235m}U$ population by conventional α-spectrometry, these predictions provide a quantitative estimate of the number of recoils collected. Combining the predicted total collection efficiencies with the measured $^{239}Pu$ source activities and active areas reported in [13] gives the corresponding area-normalised collection rates. Predictions indicate that $^{239}Pu$ source thicknesses of approximately 45–55 nm provide the highest $^{235m}U$ collection rates per unit area under the DICE 2.0 collection configuration. This provides a practical basis for selecting source thicknesses according to the required recoil yield, rather than considering source activity or recoil efficiency alone.

The Geant4 recoil-trajectory analysis indicates that collected $^{235m}U$ recoils become implanted within the collection assembly materials rather than simply deposited on their surfaces. Approximately 48 % of collected recoils are implanted in the Ti-foil host material, and the remainder in the supporting assembly components, with an overall mean projected implantation depth of 8.98(3) nm. The mean implantation depth decreases with increasing $^{239}Pu$ source thickness before approaching a plateau at approximately 25–35 nm. This demonstrates that source thickness influences not only the number of recoils collected, but also their implantation locations within the collection assembly, suggesting implications for both subsequent electron escape and environment-dependent nuclear decay.

The overall IC-electron detection efficiencies ranged from 0.85(8) % to 1.54(16) %,

increasing with source thickness before remaining broadly similar for the thicker sources. This behaviour is qualitatively consistent with the simulated implantation-depth dependence, suggesting that changes in the recoil-implantation distribution may influence the probability of IC-electron escape. A quantitative assessment of this relationship would require dedicated low-energy electron-transport simulations.

An effective $^{235m}U$ half-life of 26.126(62) min was measured under the combined material conditions of the standard Ti-foil host material collection assembly. The uncertainty is reduced by a factor of 6.5 compared with the preliminary measurement of 26.2(4) min obtained using the DICE prototype [12]. The consistency of the half-lives obtained from repeated collections using the same recoil-ion source, as well as those obtained using different recoil-ion sources, demonstrates the precision and repeatability achieved with DICE 2.0.

Measurements using Zr, Ti, Ni, Al and Re host materials revealed statistically significant differences between the effective half-lives, demonstrating the sensitivity of DICE 2.0 to small variations in the $^{235m}U$ half-life arising from changes in the implantation environment. A constrained double-exponential analysis enabled estimation of the host-associated half-lives, ranging from 26.01(16) min for Zr to 26.99(17) min for Re, corresponding to a relative difference of approximately 3.8 %. These estimates exhibited a general tendency to increase with the electronegativity of the foil material, motivating more systematic investigations of this relationship. Further developments of the collection assembly offer the possibility of establishing better-defined implantation environments. In particular, collection assemblies constructed from a single material would remove the need to distinguish decay contributions from different assembly materials.

Together, these results establish DICE 2.0 as a quantitative platform for investigating $^{235m}U$ recoil-collection, subsequent low-energy IC-electron emission and the dependence of nuclear deexcitation on the host material and chemical environment. By combining experimentally informed recoil-collection predictions with controlled under-vacuum transfer and low-energy electron counting, the apparatus provides a useful foundation for improving recoil-ion source performance, characterising low-energy IC-electron detection and investigating material-dependent nuclear $^{235m}U$ deexcitation.

## Declaration of competing interest

The authors declare no conflict of interest in this work.

## Funding

This project has received funding from the European Union’s Horizon 2020 Research and Innovation Programme under grant agreement number 861198, project ‘LISA’ (Laser Ionization and Spectroscopy of Actinides) Marie Sklodowska-Curie Innovative Training Network (ITN). Open Access funding enabled and organised by Projekt DEAL.

## Data availability

The data supporting the findings of this study are available within the paper and the references cited. Additional data are available from the corresponding author, L.E. Reed, upon reasonable request.

## CRediT authorship contribution statement

Lauren E. Reed: Conceptualization, Data Curation, Investigation, Methodology, Formal analysis, Funding acquisition, Project administration, Software, Supervision, Validation, Visualization, Writing – original draft, Writing – review & editing. Dennis Renisch: Conceptualization, Investigation, Resources, Supervision, Writing – review & editing. Clemens Zirbes: Conceptualization, Investigation, Resources. Jean Velten: Conceptualization, Writing – review & editing. Christoph E. Düllmann: Conceptualization, Funding acquisition, Supervision, Writing – review & editing. All authors approved the final version of the manuscript and accept responsibility for its content.

## Acknowledgments

The authors thank S. Nagy, T. Kieck and the staff of the workshops at JGU TRIGA for their guidance in commissioning DICE 2.0.

# Supplementary Information

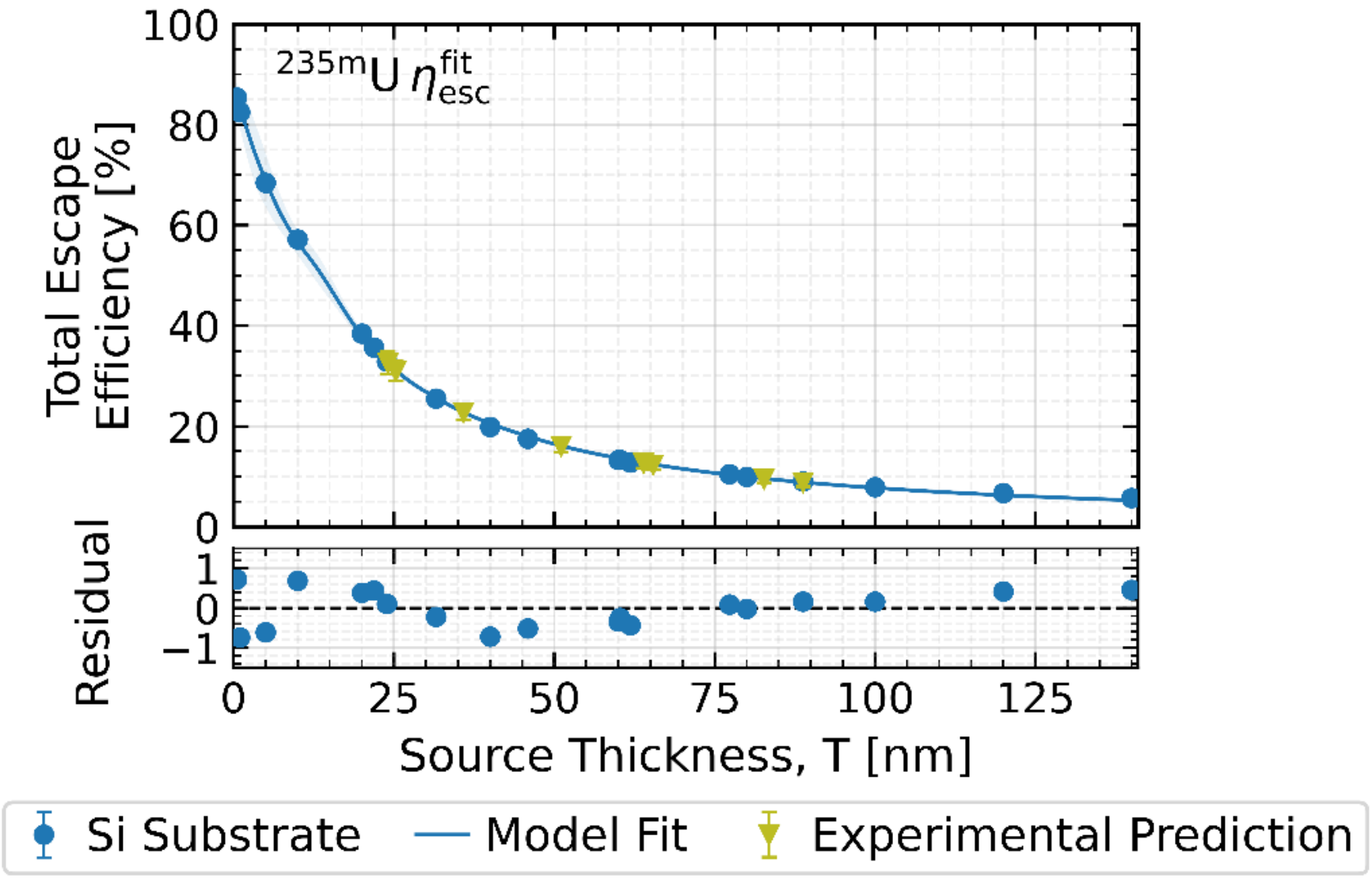

**Figure S1:** Total $^{235m}U$ recoil escape efficiency as a function of $^{239}Pu$ source thickness for a Si substrate. The simulated total escape efficiencies, corresponding fitted function, residuals and $\pm 1\sigma$ predictive uncertainty bands are reported in [17]. The shaded bands represent the $\pm 1\sigma$ predictive uncertainty, combining propagated fitted-parameter uncertainty and residual scatter. The lower panel shows the residuals between the simulated efficiencies and the fitted function. Triangles indicate the predicted total escape efficiencies obtained by evaluating the fitted function at each experimental $^{239}Pu$ source thickness used in the DICE 2.0 measurements. Their error bars represent the total $1\sigma$ uncertainty, including fitted-parameter uncertainty, residual scatter and propagation of the experimental source-thickness uncertainty.

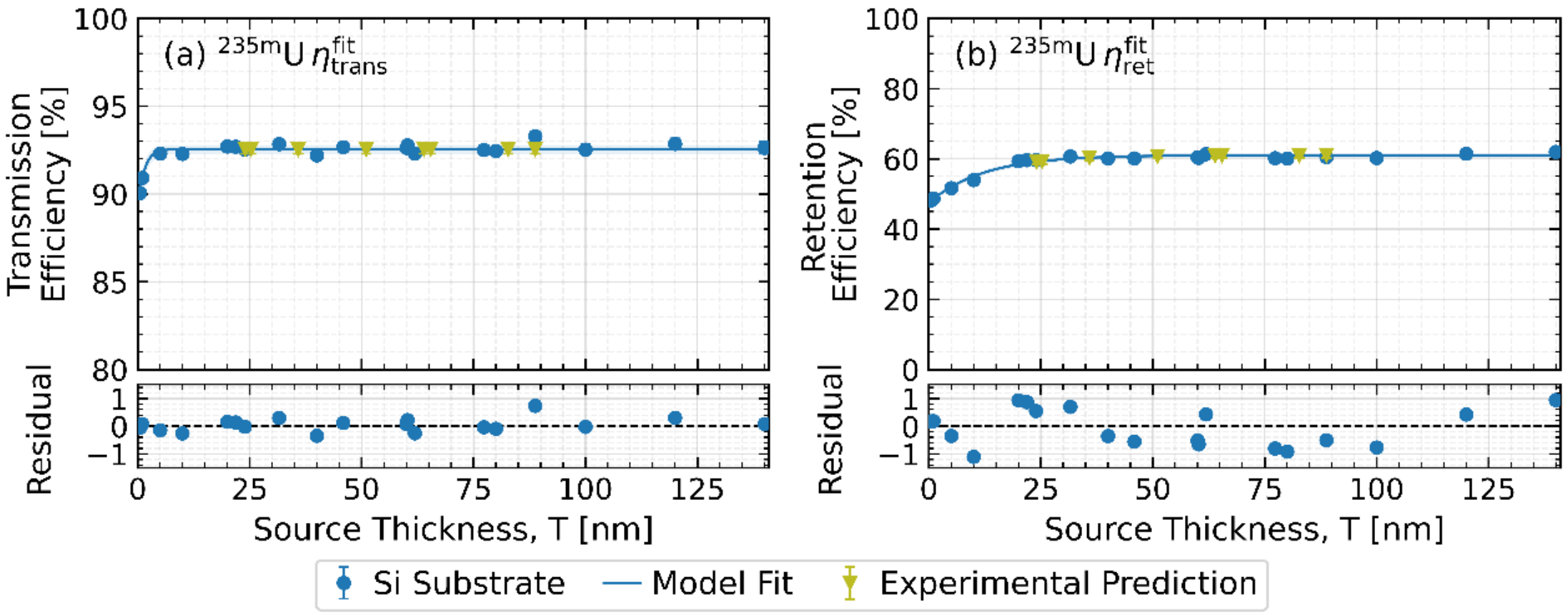

**Figure S2:** $^{235m}U$ recoil (a) transmission and (b) retention efficiencies as functions of $^{239}Pu$ source thickness for a Si substrate, including fitted models, residuals and $\pm 1\sigma$ predictive uncertainty bands. The simulated transmission and retention efficiencies, corresponding fitted function, residuals and $\pm 1\sigma$ predictive uncertainty bands are reported in [17]. The shaded bands represent the $\pm 1\sigma$ predictive uncertainty, combining propagated fitted-parameter uncertainty and residual scatter. The lower panels show the residuals between the simulated efficiencies and the fitted function. Triangles indicate the predicted respective efficiencies obtained by evaluating the fitted function at each experimental $^{239}Pu$ source thickness used in the DICE 2.0 measurements. Their error bars represent the total $1\sigma$ uncertainty, including fitted-parameter uncertainty, residual scatter and propagation of the experimental source-thickness uncertainty.

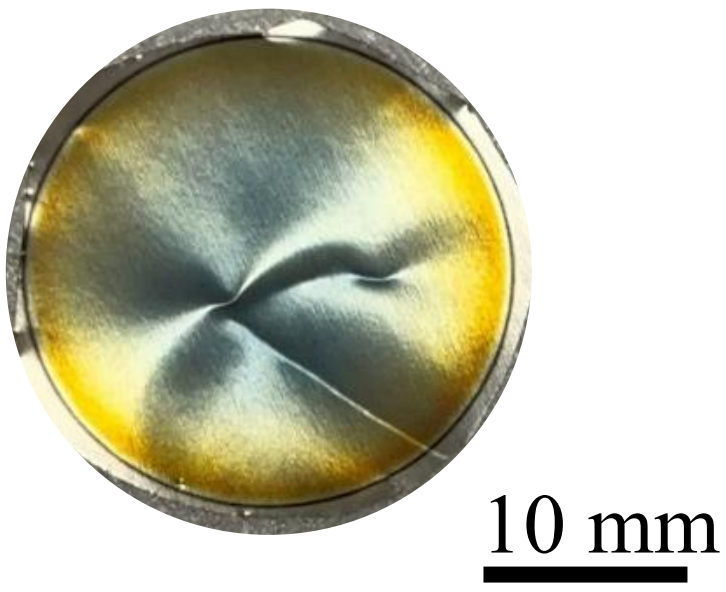

**Figure S3:** Image of $^{239}Pu$ recoil-ion source 17a, deposited on Ti substrate. This source was excluded for overall $^{235m}U$ half-life comparison and IC-electron detection efficiency interpretation due to anomalous counting behaviour, attributed to bending in its substrate, which may have changed the recoil-implantation depth and material distribution during collection compared to other sources deposited on planar substrates.

**Table S1:** Pairwise comparisons of the effective and host-associated $^{235m}U$ half-lives presented in Table 5. Differences are expressed in units of their combined standard uncertainty ($\sigma$), accounting for shared uncertainties in the double-exponential results. Statistically significant differences are highlighted in bold.

| Host material comparison | Effective $^{235m}U$ half-life significance [$\sigma$] | Host-associated $^{235m}U$ half-life significance [$\sigma$] |
| --- | --- | --- |
| Zr–Ti | 2.00 | 1.53 |
| Zr–Ni | **2.94** | **2.92** |
| Zr–Al | **5.49** | **4.46** |
| Zr–Re | **5.74** | **4.66** |
| Ti–Ni | 1.36 | 1.19 |
| Ti–Al | **3.25** | 2.33 |
| Ti–Re | **3.46** | 2.58 |
| Ni–Al | 1.11 | 1.12 |
| Ni–Re | 1.24 | 1.28 |
| Al–Re | 0.16 | 0.16 |